\documentclass[twocolumn,
superscriptaddress,
nobibnotes,
amsmath,amssymb,
pre,
]{revtex4-2}

\usepackage[dvipsnames]{xcolor}
\usepackage{graphicx}
\usepackage[separate-uncertainty, separate-uncertainty-units=single, per-mode = symbol]{siunitx}
\usepackage{multirow}
\usepackage{floatrow}
\usepackage{graphicx}
\definecolor{darkblue}{rgb}{0,0,0.6}
\definecolor{darkred}{rgb}{0.6,0,0}
\usepackage[colorlinks=true,urlcolor=darkblue,citecolor=darkblue, linkcolor=darkred,hyperfootnotes=false]{hyperref}

\DeclareSIUnit{\poise}{P}

\newcommand{\dd}{\mathrm{d}}

\newcommand{\dk}{\Delta\kappa}
\newcommand{\rr}{\boldsymbol{r}}
\newcommand{\mcW}{\mathcal{W}}
\newcommand{\XX}{\boldsymbol{X}}

\newcommand{\ind}[1]{_{\mathrm{#1}}}
\newcommand{\uplate}{U_\mathrm{plate}}
\newcommand{\ugeom}{U_\mathrm{geom}}
\newcommand{\err}{\epsilon_{rr}}

\newcommand{\ert}{\epsilon_{r\theta}}

\newcommand{\ett}{\epsilon_{\theta\theta}}

\begin{document}

\title{Curvotaxis of floating sheets and shells}

\author{Monica~M.~Ripp}
\affiliation{Department of Physics, Syracuse University, Syracuse, NY 13244}

\author{Raj~De}
\affiliation{Department of Physics, Syracuse University, Syracuse, NY 13244}

\author{Jordan~V.~Barrett}
\affiliation{Department of Physics, Syracuse University, Syracuse, NY 13244}

\author{Carson~T.~Bridigum}
\affiliation{Department of Physics, St.~Olaf College, Northfield, MN 55057}

\author{Atlas~Conger}
\affiliation{Department of Physics, St.~Olaf College, Northfield, MN 55057}

\author{Elise~Jutzeler}
\affiliation{Jamesville-DeWitt High School, DeWitt, NY 13214}

\author{Elizabeth~Lawson-Keister}
\affiliation{Department of Physics, Syracuse University, Syracuse, NY 13244}

\author{Thomas~Procopio}
\affiliation{Nottingham High School, Syracuse, NY 13210}

\author{Zachariah~S.~Schrecengost}
\affiliation{Department of Physics, Syracuse University, Syracuse, NY 13244}

\author{Vincent~D\'emery}
 \email{vincent.demery@univ-lyon1.fr}
\affiliation{Université Lyon 1, CNRS, ILM, UMR 5306, Villeurbanne, France}

\author{Joseph~D.~Paulsen}
\email{paulse8@stolaf.edu}
\affiliation{Department of Physics, Syracuse University, Syracuse, NY 13244}
\affiliation{Department of Physics, St.~Olaf College, Northfield, MN 55057}

\begin{abstract}
Many objects from microparticles to insects can climb curved liquid menisci by distorting the liquid interface around them. 
Here we investigate how a flexible sheet moves along a curved liquid interface. 
By measuring the speed of a circular polymer film on an axisymmetric meniscus of a viscous liquid, we access the energy landscape. 
At small interface curvatures, the energy is consistent with previous theory for a stretching-dominated regime. 
At large interface curvatures, we uncover a new regime in the energy, which coincides with the appearance of wrinkles and is captured by a model assuming the sheet to be inextensible yet free to compress via wrinkling. 
The motion of the sheet on low viscosity liquids is well described by combining the computed energy landscape with the Basset force. 
Experiments with curved shells show that they too seek regions that match their intrinsic curvature, which could be useful for sensing curvatures or delivering cargo to precise locations. 
\end{abstract}

\maketitle

Thin solid films readily adsorb to fluid interfaces to lower the interfacial energy~\cite{Kumar18}. 
Once there, they can access a wide range of deformations based on the local interface shape. 
Beyond mere bending, a thin film can accommodate local compression by buckling excess length into short-wavelength, small-amplitude undulations such as wrinkles or crumples~\cite{King12,Paulsen15,Oshri15,Schleifer19,Bense20,Bella26,Yang26}. 
In this way, a wrinkled sheet may approximate doubly-curved geometries, such as spheres and saddles, all while staying within the local Hookean response of the material~\cite{Hure12,Grason13,Paulsen19,Davidovitch19}. 
Such asymptotic isometries~\cite{Vella15} are relevant to any sufficiently thin yet stiff material, from glassy polymers to two-dimensional solids such as graphene. 
As the sheet wrinkles, it brings material points closer, which in turn exposes new liquid surface area outside its boundary. 
The wrinkly deformations thus couple to the energy of the interface around them \cite{Paulsen15,Kumar20}. 
Whether wrinkled films are propelled along interfaces, and how strong the forces are, remain unexplored frontiers. 
The answers could impact the control of two-phase fluids \cite{Kumar18} and our understanding of forces on solid rafts within biological membranes \cite{Zimmerberg06}. 

How a solid body couples to a fluid topography depends on the details~\cite{Bush06,Liu18}. 
Large particles clump together or climb menisci primarily via buoyancy~\cite{Vella05,Ho19}, by way of the isotropic or ``monopole'' deformation they make to the interface around them. 
Small particles lack this monopole but their randomly pinned contact line may be expanded in multipoles; the quadrupole is generically the strongest to survive~\cite{Stamou00,Yao15}. 
Circular discs that are too thin to carry multipoles of any order are nevertheless predicted to couple to curvature gradients on an interface, due to their elastic bending or stretching~\cite{Barakat22}.
An ultrathin film has significantly more freedom to deform via small-scale wrinkles~\cite{Schrecengost25}. 
How does such a flexible film respond to an interfacial curvature gradient~\cite{Yao13}? 

\begin{figure}
  \includegraphics[width=\textwidth]{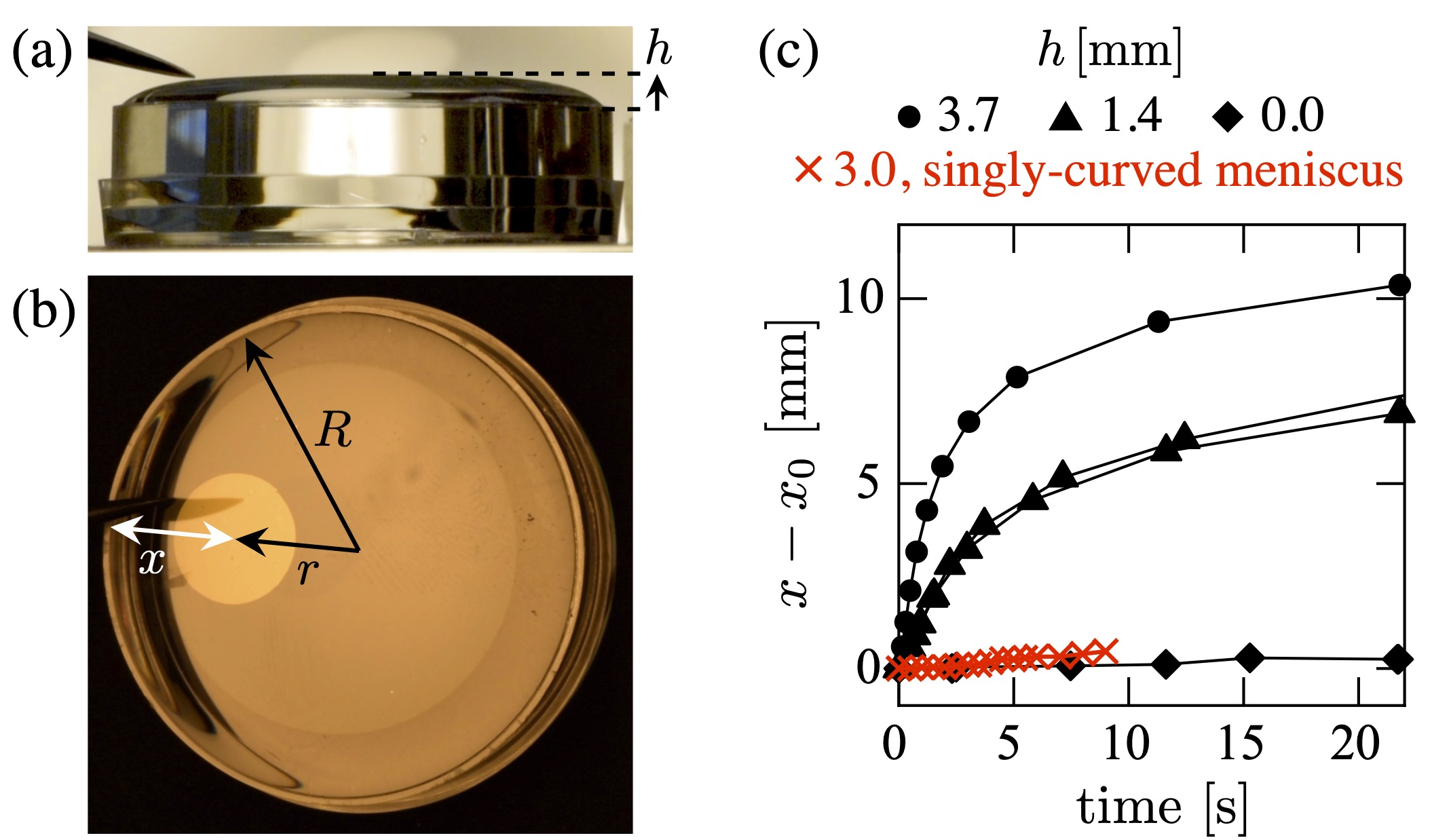}
  \caption{
    (a,b) Side and top views of the experiment, showing the overfill height $h$, dish radius $R$, sheet location $r$, and distance from the edge, $x = R-r$. 
    The pictured sheet has radius $W = \qty{4.6}{\milli\meter}$ and the liquid has $h=\qty{2.4}{\milli\meter}$. 
    (c) Displacement versus time for films with $W = \qty{4.6\pm.2}{\milli\meter}$, $t = \qty{120}{\nano\meter}$, $R=\qty{17.7}{\milli\meter}$ (black markers), and for different values of $h=0$, $1.4$ (two trials) and $\qty{3.7}{\milli\meter}$, and a singly-curved meniscus, $R \to \infty$ (red markers).
  }
  \label{fig:1}
\end{figure}

Here we answer this question by studying the self-propulsion of an ultrathin ($\sim$$\qty{100}{\nano\meter}$) circular sheet away from the meniscus at the edge of an overfilled dish (Fig.~\ref{fig:1}). 
By measuring the propulsion speed on a viscous liquid, we extract the system energy as a function of the film location. 
Our measurements at small interface curvatures are consistent with recent predictions using plate theory~\cite{Aharoni16,Barakat22}. 
At large curvatures, we uncover a new regime where wrinkles reduce the system energy, and we derive energies in this wrinkly limit~\cite{Schrecengost25} in excellent agreement with the experiments. 
Combining the found energy landscape with the Basset force, we are able to describe the motion of the sheet on a low viscosity liquid such as water.
Finally, whereas initially-planar films seek flat regions, we show that intrinsically-curved shells move towards curved areas. 
Our results provide a route for transporting thin solids along curved liquid topographies.

In the experiment, a circular plastic petri dish is overfilled with water so that a curved meniscus forms around the edge due to the air-water interfacial tension, $\gamma$ (Figs.~\ref{fig:1}a,~\ref{fig:1}b, App.~\ref{app:experimental_details}). 
By varying the amount of water, we can vary the height $h$ of this meniscus from $0 < h < \qty{3.7}{\milli\meter}$. 
The meniscus is pinned to the edge of this dish, a circle of radius $R=\qty{17.7}{\milli\meter}$. 
Because $R$ is much larger than the capillary-gravity length, $\ell_c = \sqrt{\gamma / (\rho g)}$, the water approaches a flat profile over the center of the dish. 
To characterize the geometry of the interface, we fit the side-view profiles to numerical solutions of the axisymmetric Young-Laplace equation.
This process provides measurements of the interfacial tension, $\gamma$ and the principal curvatures, $\kappa_x$, $\kappa_y$, (Fig.~\ref{fig:6}b) as a function of the distance to the meniscus edge, $x = R - r$.

We deliver a spin-coated circular polystyrene film of thickness $69<t<\qty{300}{\nano\meter}$ and radius $4.4 < W < \qty{5.0}{\milli\meter}$ to this interface. 
The film has a Young's modulus $E=3.4$ GPa and Poisson's ratio $\Lambda=0.34$, which may be cast as stretching and bending moduli: $Y = Et$ and $B = Et^3/[12 (1-\Lambda^2)]$, respectively. 
We pull the film towards the meniscus with a metal tip that temporarily adheres to the top of the sheet. 
Lifting the probe releases the sheet from rest. 
The sheet spontaneously moves towards the center of the dish (Supplementary Movie 1). 
Defining the initial location of the sheet as $x_0$, Fig.~\ref{fig:1}c shows the displacement $x-x_0$ versus time for three different meniscus heights, $h$. 
The data for $h=\qty{3.7}{\milli\meter}$ show the sheet moving away from the meniscus and then slowing down within the central, flat region of the interface. 
Reducing the height to $h=\qty{1.4}{\milli\meter}$, the sheet is propelled consistently slower. 
At $h=\qty{0.0}{\milli\meter}$, the propulsion vanishes and the sheet remains near the edge of the dish. 

\begin{figure}
  \includegraphics[width=\textwidth]{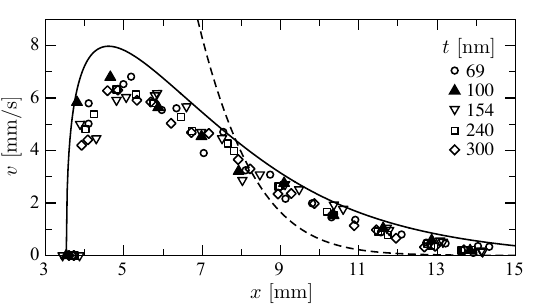}
  \caption{
    Film velocity versus position for different film thicknesses, showing no dependence on thickness. 
    Here, $W=\qty{4.8 \pm 0.2}{\milli\meter}$, $h=\qty{3.6 \pm 0.1}{\milli\meter}$, and $R=\qty{18.5}{\milli\meter}$. 
    The finite-viscosity theory, Eq.~\ref{eq:dynamics_memory} evaluated for the $t=\qty{100}{\nano\meter}$ parameters, captures the data. 
    Dashed line: Overdamped dynamics. 
    Both predictions use a smooth minimum function of Eqs.~\ref{eq:platetheory_K} and \ref{eq:du} for the energy.
  }
  \label{fig:2}
\end{figure}

To disentangle the possible roles of the Gaussian curvature and the mean curvature of the interface, we place a glass microscope slide across the petri dish, creating a singly-curved meniscus with mean curvature but no Gaussian curvature~(App.~\ref{app:singly_curved_meniscus}).
A sheet released near this meniscus remains at rest (Fig.~\ref{fig:1}c). 
These results suggest a central role for Gaussian curvature in this process. 
We return to the circular meniscus for the remainder of the study. 
Next we probe the effect of thickness on the dynamics. 
Figure~\ref{fig:2} shows the measured velocity versus position as we vary $t$ from $69$ to $\qty{300}{\nano\meter}$. 
Intriguingly, the data show no trend with thickness over this range.

\begin{figure}
  \includegraphics[width=\textwidth]{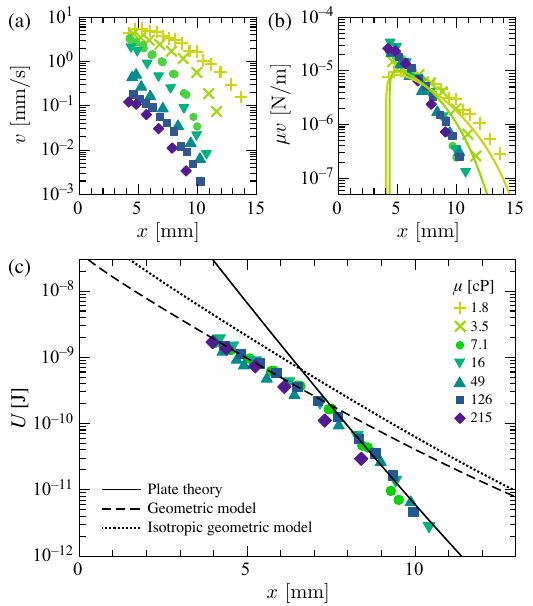}
  \caption{
    (a) Film velocity versus position for a range of liquid viscosities $\mu$, holding fixed $t=\qty{120}{\nano\meter}$,
$W=\qty{4.7 \pm 0.2}{\milli\meter}$, $h=\qty{3.5 \pm 0.2}{\milli\meter}$, and $R=\qty{18.5}{\milli\meter}$.
    Two experiments at $\mu = \qty{7.1}{\centi\poise}$ with the same sheet are shown.
    (b) Velocity multiplied by viscosity.
    Solid lines: Low-viscosity theory, Eq.~\ref{eq:dynamics_memory}.
    (c) Potential energy, $U$, computed from the velocity data in panel (b), restricted to $\mu \geq \qty{7.1}{\centi\poise}$.
    Solid line: Plate theory~\cite{Aharoni16}, Eq.~\ref{eq:platetheory_K}. 
    Dashed line: Geometric model, Eq.~\ref{eq:du2}. 
    An isotropic version of the geometric model, using $K(x)$ from the experiment but fixed $\kappa_y/\kappa_x = 1$ is also shown (dotted line).
    All theory curves use the curvatures and parameters from the $\qty{49}{\centi\poise}$ experiment (Fig.~\ref{fig:6}).
  }
  \label{fig:3}
\end{figure}

To make progress from the experiments, we quantify the system energy as a function of the sheet location. 
To this end, we develop a series of experiments that repeat the protocol of Fig.~\ref{fig:1} using a series of water-glycerol mixtures that vary the liquid viscosity from $\mu = 1.8$ to $\qty{215}{\centi\poise}$ while holding the density and surface tension approximately constant ($1048 < \rho < \qty{1236}{\kilogram\per\cubic\meter}$ and $63 < \gamma < \qty{70}{\milli\newton\per\meter}$). 
The meniscus radius $R$ and height $h$ are held constant. 
Releasing the sheets of radius $W=\qty{4.7}{\milli\meter}$ on these fluids, Fig.~\ref{fig:3}a shows the measured speed $v=dx/dt$ as a function of position. 
Seeking the relative roles of inertial versus viscous drag, Fig.~\ref{fig:3}b plots the product of the velocity and the fluid viscosity. 
The data with $\mu \geq \qty{7.1}{\centi\poise}$ collapse onto a single curve. 
This collapse indicates a regime of overdamped dynamics where all the potential energy is dissipated by Stokes drag: $F = \mathcal{W} \mu v$, where $\mathcal{W}$ is a geometry-dependent prefactor with units of length. 
For the purposes of the drag law, we model the sheet as a rigid disk of radius $W$ and zero thickness dragged along the surface of a pool of constant depth, yielding $\mathcal{W} = \qty{31.7}{\milli\meter}$ (App.~\ref{app:drag_model}). 
This instantaneous drag is equal to the driving force: 
\begin{equation}\label{eq:energy}
-\frac{\partial U}{\partial x} = \mathcal{W} \mu v \ ,
\end{equation}
where $U(x)$ is the system energy. 
Using Eq.~\ref{eq:energy}, we obtain $U(x)$ by numerically integrating the measured radial velocity.  
These energy data collapse onto a master curve, with energies ranging from nanojoules down to a few picojoules (Fig.~\ref{fig:3}c). 
We now seek to rationalize this curve. 

The elastic energy of a flat circular plate forced to conform to an interface with a finite Gaussian curvature $K$ has been computed by Aharoni \textit{et al.}, who obtained~\cite{Aharoni16}
\begin{equation}\label{eq:platetheory_K}
  \uplate=\frac{\pi}{384}YW^6K^2.
\end{equation}
The same energy scaling has been obtained previously in axisymmetric configurations~\cite{Grason13,Hohlfeld15}.
Aharoni \textit{et al.} work in a limit where the Gaussian curvature $K$ is uniform at the scale of the sheet, which is not the case in our experiments where $W > \ell_c$. 
Nevertheless, we proceed by assuming that our large curvature gradients do not upset the leading-order energy.
More recently, Barakat \& Squires~\cite{Barakat22} showed that Eq.~\ref{eq:platetheory_K} 
also applies to a liquid interface, provided that (i) the displacements are large compared to the thickness of the sheet and (ii) the stretching stresses from the geometric confinement of the curved interface are small compared to the isotropic tension exerted by surface tension: $B/W^2 \ll Y W^2 |K| \ll \gamma$.
Barakat \& Squires found an additional contribution of the mean curvature. 
Taking it into account reverses the force so that it points towards the meniscus; this seems unphysical so we choose not to retain it. 
Plugging the measured interfacial curvature from Fig.~\ref{fig:6} into Eq.~\ref{eq:platetheory_K}, we plot the predicted system energy from plate theory (Fig.~\ref{fig:3}c), which is in excellent agreement with the data at $x > \qty{8}{\milli\meter}$. 
At smaller $x$ where the interface is more curved, the data depart from the plate theory. 
This change in scaling accompanies the appearance of wrinkles~(App.~\ref{app:wrinkle_morphology}). 
Such wrinkling transitions are driven by increasing confinement~\cite{King12}, i.e., sufficiently large values of $W^2 |K| Y/\gamma$, which is opposite to the limit considered by Barakat \& Squires~\cite{Barakat22}. 
In the dual limit of large confinement and high bendability~\cite{King12}, a geometric model has been developed that considers the sheet as inextensible yet free to bend and compress, through the formation of small-amplitude short-wavelength wrinkles. 
This model has described the wrapping of a liquid droplet by a thin sheet~\cite{Paulsen15}, the indentation of a floating polymer film~\cite{Ripp20}, and other 
interfacial phenomena~\cite{Paulsen17,Schrecengost25}. 
Of particular relevance to the present problem, the shape of the sheet has been determined when the interface has uniform principal curvatures $\kappa_x$ and $\kappa_y$~\cite{Schrecengost25}. 
We again assume that the curvatures are constant at the scale of the sheet, as we did above for small confinement. 
This allows us to use the results of Ref.~\cite{Schrecengost25} for the out-of-plane displacement of the sheet:
\begin{equation}
  \zeta(s,\theta)=c_2(s)\cos(2\theta)+c_0(s),
\end{equation}
where $c_j(s)$ are piecewise polynomial functions of the distance $s$ to the center of the sheet~\cite{Schrecengost25}.

\begin{figure}[tb]
\includegraphics[width=0.7\textwidth]{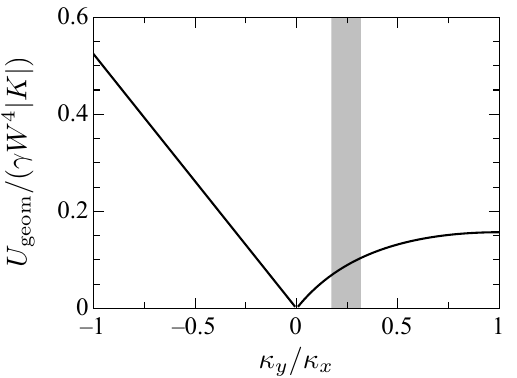}
\caption{
Energy gain of placing the sheet on a curved interface minus the energy gain of placing the sheet on a flat interface. 
This energy difference $U_\text{geom}$ is normalized and plotted as a function of the ratio of curvatures. 
The gray band shows the range of $\kappa_y/\kappa_x$ probed in the experiment. 
}
\label{fig:4}
\end{figure}

In the geometric model, the sheet does not store elastic energy. 
At a scale where the effect of gravity can be neglected, the energy of the system thus reduces to 
\begin{equation}
  \ugeom=\gamma A_\text{free}-PV,
\end{equation}
where $A_\text{free}$ is the area of the interface not covered by the sheet, $P$ is the local pressure and $V$ is the volume of liquid. 
The energy cost for bringing the sheet from a flat interface is~(App.~\ref{app:energy})
\begin{multline}\label{eq:du}
  \frac{\ugeom}{\pi\gamma W^4} = \frac{H^2}{4}+\frac{\dk^2}{8}-\frac{2H}{W^4}\int_0^W s^2 c_0'(s)\dd s \\
  + \frac{c_2(W)^2}{W^4} - \frac{\dk c_2(W)}{W^2}-\frac{2a_0(W)}{W^3},
\end{multline}
where $H=(\kappa_x+\kappa_y)/2$ and $\Delta\kappa=\kappa_x-\kappa_y$, and $a_0(r)$ is the angular average of the radial displacement.
This cost takes into account the deformation of the interface covered by the sheet as well as its deformation outside the sheet.
The last term corresponds to the liquid interface uncovered by the inward motion of the edge of the sheet, which can be obtained by using the fact that the sheet is under radial tension, so that its radial strain is zero.
The resulting energy takes the form
\begin{equation}\label{eq:du2}
  \ugeom=\gamma W^4|K|f\left(\frac{\kappa_y}{\kappa_x}\right),
\end{equation}
where the function $f(k)$ encodes the dependence on the anisotropy of the interface; it is shown in Fig.~\ref{fig:4} over the range $k=\kappa_y/\kappa_x\in[-1,1]$, and it satisfies $f(1/k)=f(k)$ by symmetry.
The predicted energy is in excellent agreement with the experimental energy landscape (Fig.~\ref{fig:3}c). 
The anisotropy has a noticeable effect: at the location where the sheet is released, the interface has an anisotropy of $\kappa_y / \kappa_x \simeq 0.2$, where the function $f$ (and hence the energy) is a factor of $2$ lower than for an isotropic interface. 
As a consequence, assuming an isotropic interface overestimates the energy (Fig.~\ref{fig:3}c).

We now return to low viscosity experiments with water (Fig.~\ref{fig:2}) and water-glycerol mixtures (Fig.~\ref{fig:3}b).
For these liquids, the time $\tau$ for the momentum generated by the motion of the sheet to diffuse through fluid cannot be neglected, resulting in a delayed response.
Adding the Basset force to the Stokes drag force, we obtain~\cite{landau1987FluidMechanics} (App.~\ref{app:dynamics})
\begin{equation}\label{eq:dynamics_memory}
  v(t) = -\frac{1}{\mu \mathcal{W}}\int_0^tG(t-t')\frac{\partial U}{\partial x}(x(t'))dt',
\end{equation}
with the memory kernel
\begin{equation}
  G(t) =\frac{1}{\sqrt{\pi\tau t}}-\frac{1}{\tau}e^{t/\tau}\mathrm{erfc}\left(\sqrt{\frac{t}{\tau}}\right).
\end{equation}
The diffusion time is given by
\begin{equation}
  \tau=a\frac{W^2}{\nu},
\end{equation}
where $\nu$ is the kinematic viscosity of the liquid and $a \simeq 0.22$ is a numerical constant determined from the drag law~(App.~\ref{app:dynamics}). 
In the high viscosity limit, $\tau\to 0$, $G(t)\to\delta(t)$, and the overdamped dynamics~\eqref{eq:energy} is recovered.
With our theoretical expressions for the energy landscape, the dynamics~\eqref{eq:dynamics_memory}  can be integrated without any free parameter.
The results are shown in Figs.~\ref{fig:2} and~\ref{fig:3}(b).
The prediction captures the increase of the velocity followed by its relaxation, where the sheet retains its speed for longer than in the overdamped dynamics (Fig.~\ref{fig:2}, dashed line).

\begin{figure}[tb]
\includegraphics[width=\textwidth]{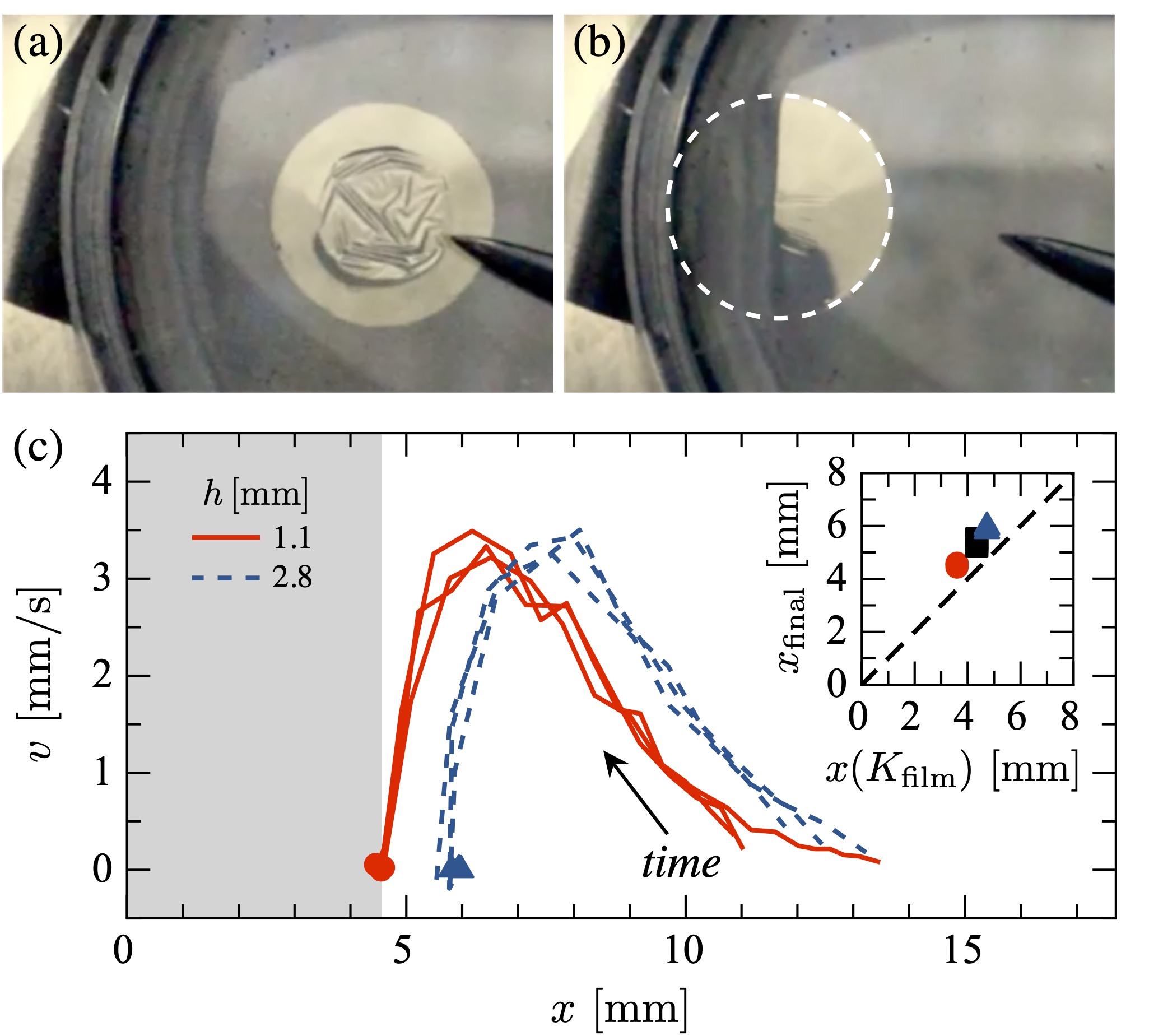}
\caption{
Curvotaxis of wrinkled shells.
(a) A spherically-curved shell with radius of curvature $R_\text{film} = \qty{39.6}{\milli\meter}$, cutout radius $W = \qty{4.6}{\milli\meter}$, and $t=\qty{125}{\nano\meter}$ is released near a meniscus in a circular dish of water with $R = \qty{17.7}{\milli\meter}$ and $h = \qty{1.1}{\milli\meter}$. 
(b) Six seconds later, the shell has moved to the meniscus and the wrinkled core has disappeared. 
The shell is outlined for clarity. 
(c) Velocity for three trials at two meniscus heights, with the same shell. 
The region $x < W$, where the film would touch the interface edge, is shaded. 
\textit{Inset:} Final resting location of the shell, $x_\text{final}$ versus $x(K_\text{film})$, the location where the Gaussian curvature of the meniscus equals $K_\text{film} = 1/R_\text{film}^2$. 
Three trials are recorded for each $h$. 
The smallest and largest $h$ correspond to the main panel. 
}
\label{fig:5}
\end{figure}

Moving beyond initially-planar films, one imagines intrinsically-curved films might seek locations that match their own curvature, as seen for solid confinement~\cite{Aharoni16}. 
We manufacture ultrathin spherical caps~\cite{Timounay21} with intrinsic radius $R_\text{film} = \qty{39.6}{\milli\meter}$, cutout radius $W=\qty{4.6}{\milli\meter}$, and $t=\qty{125}{\nano\meter}$. 
The shells are relatively shallow (maximum slope $W/R_\text{film} = 0.12$) but their cutout radius is not small compared to curvature gradients as $W > \ell_c$. 
Figure~\ref{fig:5}a shows this shell floating on an overfilled circular petri dish of water, far from the meniscus. 
In response to the gravity and surface tension of the bath, the shell forms a wrinkled core with an annular stretching rim~\cite{Timounay21,Tobasco22}. 
Once released, it spontaneously migrates to the curved meniscus and the wrinkling subsides (Fig.~\ref{fig:5}b and Supplementary Movie 2). 
Figure~\ref{fig:5}c shows the dynamics as the shell approaches the meniscus, reaches a maximum speed, and then slows to a stop. 
We then repeat the experiment with the same shell but raising the overfill height from $h=1.1$ to $\qty{2.8}{\milli\meter}$, thereby increasing the curvature everywhere. 
The same qualitative dynamics unfolds, but with an overall shift in the velocity curve and final equilibrium resting location (Fig.~\ref{fig:5}c). 

We lack a theory for the deformations and energy of a spherical shell on an anisotropic interface. 
In the absence of such a theory, we may nevertheless probe the intuitive idea that the shell seeks a location with similar Gaussian curvature. 
We measure the interface curvature as before, and we locate the position $x(K_\text{film})$ where the interface Gaussian curvature matches that of the shell. 
The inset to Fig.~\ref{fig:5}c compares $x(K_\text{film})$ to the equilibrium resting location of the shell, $x_\text{final}$. 
These quantities track each other as we vary the overfill height and hence the global curvature field, and their difference is less than $W$.

We have measured the driving force for the curvotaxis of a thin planar disc, which has distinct regimes at high and low confinement parameter. 
The regime at high confinement parameter is consistent with a geometric model whose energy we derived, with a strong dependence on any anisotropy of the interface. 
We have determined drag laws at high and low viscosity, revealing the dominant role of the Basset force in the latter case. 
Finally, we have shown that shells spontaneously migrate to curved regions. 

Exploring the dynamics of smaller films with $W \ll \ell_c$ could test predictions~\cite{Barakat22} in this theoretically cleaner case, where each film location is associated with a unique interface curvature. 
Yet, because the system energy of Eq.~\ref{eq:platetheory_K} and Eq.~\ref{eq:du2} scale with $W^6$ and $W^4$, such films experience a dramatic slowing down, making such measurements more difficult.  

Our results open multiple directions for work on floating shells. 
Given the strong dependence on curvature anisotropy that we found for planar films, we expect a full theoretical treatment of the curvotaxis of shells on an anisotropic interface to be a rich problem. 
By expanding the scope to allow for different cutout shapes~\cite{Tobasco22}, sheets and shells should also experience torques from an anisotropic interface. 
Another avenue stems from our finding that a wrinkled shell migrates to a location of similar curvature.
A shell that can modify its intrinsic curvature could thus provide another platform for navigating curved liquid topographies~\cite{Aharoni16,Cohen25,Hulikal-Narasimhamurthy26}.


\medskip

\begin{acknowledgements}
\textit{Acknowledgments---}We thank Seif Hejazine and Emily Vieru for contributing to early versions of the numerics. 
We thank Kurtis Johnson for assistance installing the spin coater. 
Funding support from NSF-DMR-2601820 is gratefully acknowledged.

\textit{Data availability---}The data and code that support the findings of this study are openly available in Zenodo~\cite{Ripp26}. 
\end{acknowledgements}

\bibliography{WrapRefs}

\appendix

\section{Experimental details}
\label{app:experimental_details}

\subsection{Polymer films}

We spin-coat dilute solutions of polystyrene ($M_n = 112.5$k, $M_w = 118.5$k, Polymer Source) in toluene ($\qty{99.9}{\percent}$, Fisher Scientific) on glass microscope slides. 
To cut a circular film, we mount the slide on a custom rotation stage and manually rotate the slide under a fixed metal scribe. 
We then float the film onto a dish of deionized water ($\gamma = \qty{72}{\milli\newton\per\meter}$), following Refs.~\cite{Huang07,Schrecengost25}. 
For each batch of spin-coated films, we capture a subset of the films on silicon wafers and measure their thickness using a white-light interferometer (Filmetrics F3). 

Intrinsically-curved shells are fabricated by spinning solutions of polystyrene in toluene on glass plano-concave spherical singlet lenses (Thorlabs), following Ref.~\cite{Timounay21}. 
For this process the thickness was found to vary from run to run, so we capture each curved film used in an experiment to measure its individual thickness.

\subsection{Singly curved meniscus}
\label{app:singly_curved_meniscus}

\begin{figure}[b]
  \includegraphics[width=\textwidth]{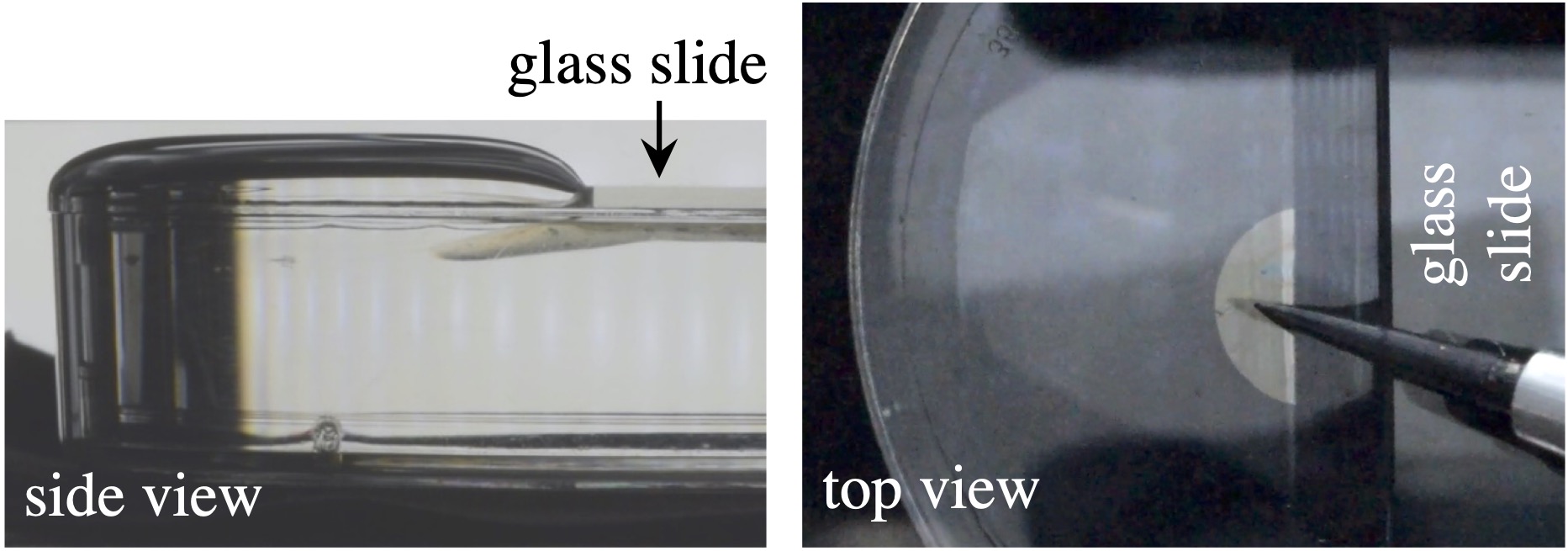}
  \caption{
    Preparing a singly-curved meniscus.
    Placing a glass slide on a circular dish of radius $R = 27.4$ mm, we produce a meniscus bounded by a semicircle when viewed from above. 
    The meniscus pinned to the straight boundary slide has nonzero mean curvature and zero Gaussian curvature. 
    A sheet released near this straight boundary is not propelled (see Fig.~1 in the main text). 
  }
  \label{fig:S1}
\end{figure}

To disentangle the possible roles of the Gaussian versus mean curvature of the meniscus, we devise a second experimental geometry where a glass slide is placed across the top of a circular petri dish, covering one half of it. 
When the dish is overfilled to $h=3.0$ mm, the water remains pinned to the long side of the glass slide, forming a straight contact line as shown in Fig.~\ref{fig:S1}. 
This meniscus is singly curved; it has mean curvature but no Gaussian curvature. 
Figure~\ref{fig:1}c in the main text shows that when a sheet is released at this straight meniscus, it remains at rest, displaying no driving force away from the meniscus. 
As a control, the same sheet was then brought over to the doubly-curved meniscus on the opposite side of the dish. 
The sheet was found to be propelled from this meniscus as expected.

\subsection{Water-glycerol mixtures}

Deionized water and glycerol ($>\qty{99}{\percent}$, Fisher Scientific and Sigma-Aldrich) are mixed using a magnetic stirrer and allowed to sit in a covered flask until all visible bubbles have risen to the surface. 
We characterize the fluid properties of each glycerol-water mixture individually. 
Viscosity is measured using glass tube viscometers (Cannon Instrument Company). 
Density is measured by micropipetting a known volume of fluid on an electronic balance. 
Surface tension is measured by fitting the side-view images to a numerical solution of the Young-Laplace equation under axial symmetry (App.~\ref{app:interfacial_curvature_analysis}). 

We deliver polymer films to the water-glycerol mixtures by floating first in deionized water, transferring the film to a large dish of glycerol solution using a blank microscope slide, and finally transferring the film to the petri dish containing the water-glycerol mixture for the experiment. 
This process aids in floating the films while reducing the introduction of pure water into the prepared water-glycerol mixtures. 
Alternatively, the water-glycerol mixture used in the experiment is characterized after the experiment concludes.

\begin{figure}
  \includegraphics[width=\textwidth]{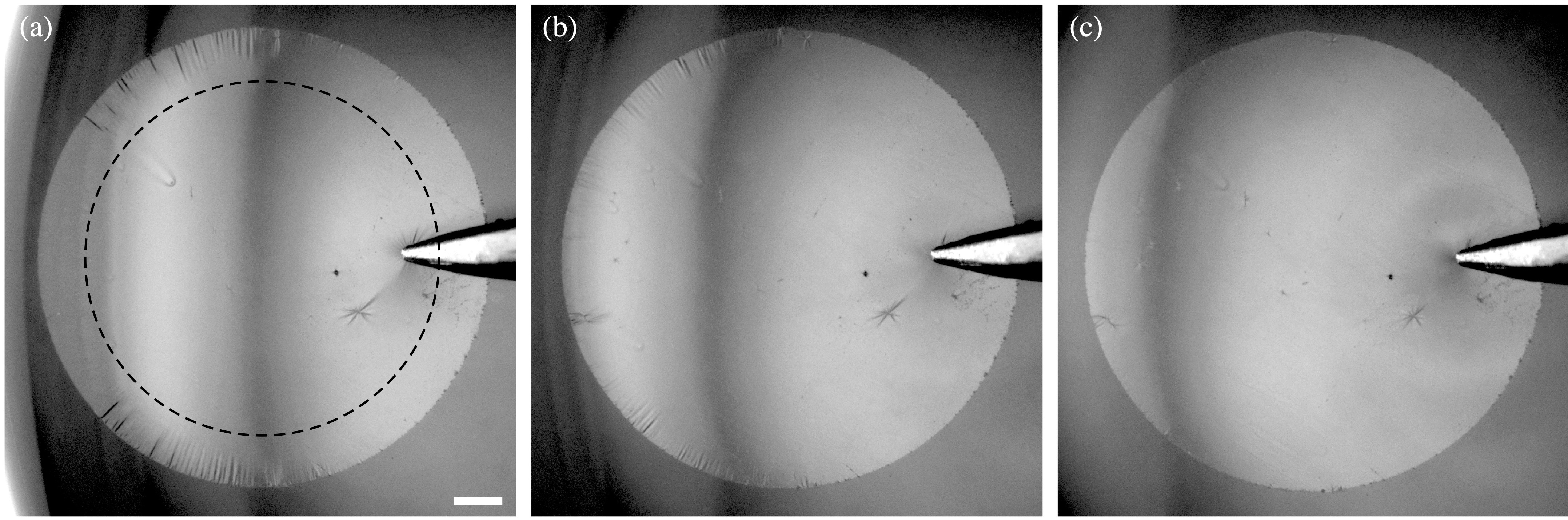}
  \caption{
    Transition from wrinkled to unwrinkled regime.
    Top-view images showing how the extent of the wrinkled region depends on the distance $x = R-r$. 
    The sheet has $t=127$ nm and $W=4.73$ mm, and the liquid is a water-glycerol mixture with $\gamma=64$ mN/m, $\rho=1216$ kg/m$^3$, $\mu=52.5$ cP, and overfill height $h=3.5$ mm. 
    (a) At $x=6$ mm, the film has radial wrinkles along part of its boundary. 
    Wrinkles along the leftmost edge are difficult to see but present. 
    Wrinkles are absent on the right of the film. 
    Dashed line: Predicted extent of the unwrinkled region using the geometric model~\cite{Schrecengost25}. 
    (b) At $x=7.5$ mm, the wrinkles are shorter in length and extent along the boundary. 
    (c) At $x=9$ mm, wrinkles are visually absent along the entire boundary. 
  }
  \label{fig:S2}
\end{figure}

\subsection{Interfacial curvature analysis}

\label{app:interfacial_curvature_analysis}

\begin{figure}[b]
  \includegraphics[width=\textwidth]{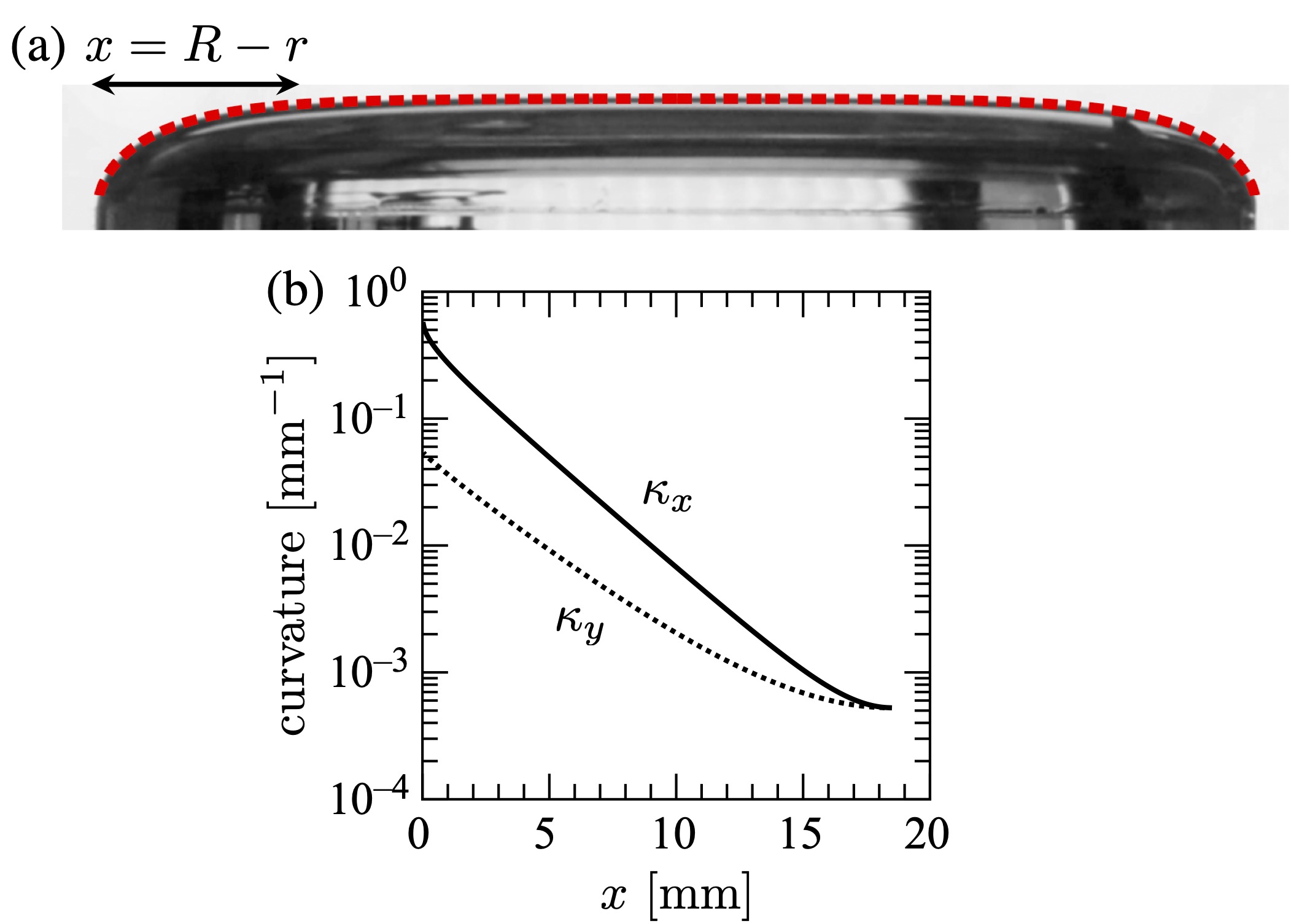}
  \caption{
    (a) Side view of the $\mu=\qty{49}{\centi\poise}$ water-glycerol mixture. 
    Dashed line: Numerical solution to axisymmetric Young-Laplace equation, used to measure the surface tension, $\gamma$, and to measure the interfacial curvature. 
    For this experiment, $t=\qty{120}{\nano\meter}$, $W=\qty{4.6}{\milli\meter}$, $\rho=\qty{1220}{\kilogram\per\cubic\meter}$, and we find $\gamma=\qty{65}{\milli\newton\per\meter}$.     
    (b) Principal curvatures, $\kappa_x$, $\kappa_y$, versus radial distance $x$ to the meniscus edge for the same experiment. 
  }
  \label{fig:6}
\end{figure}

To extract the local interfacial curvatures corresponding to our experiments, we fit experimental side-view profiles to numerical solutions of the Young-Laplace equation, 
\begin{equation}\label{eq:YL}
  \rho g z + 2 \gamma (H - H_0) = 0 \ ,
\end{equation}
where $H = (\kappa_x + \kappa_y)/2$ is the mean curvature with principal curvatures $\kappa_x$, $\kappa_y$, and $H=H_0=1/R_0$ at the origin. 
We impose axial symmetry and express the principal curvatures in terms of the local interfacial shape using an arc length parameterization described in Ref.~\cite{Marchuk15}. 
The curves then have two free parameters, $\gamma$ and $R_0$, which we adjust to obtain excellent fits like the one shown in Fig.~\ref{fig:6}a.

The numerical solutions are in the form of parametric data $X(s)$, $Z(s)$, $\phi(s)$, where $s$ is the arclength along the solution curve from the origin and $\phi$ is the angle of the curve from the horizontal. 
The principal curvatures are computable from these data as follows: $\kappa_x = d\phi/ds$ and $\kappa_y = \sin[\phi(s)]/X(s)$ \cite{Gennes04}. 
Figure~\ref{fig:6}b shows typical results, highlighting the increasing anisotropy at the edge. 
The mean curvature, Gaussian curvature, and curvature difference are then readily tabulated as a function of $r=X(s)$ or $x = R - r$.

\subsection{Energy analysis}

We manually locate $N$ sheet positions from top-view videos to collect discrete position data $\{r_i\}$ at times $\{t_i\}$. 
We calculate the radial speed at the $N-1$ midpoints using the finite difference: $v(\overline{r}_i) = |r_{i+1} - r_i|/(t_{i+1} - t_i)$ where the midpoints $\overline{r}_i = (r_{i+1} + r_i)/2$. 
The local force $F_i$ is then computed at the $N-1$ midpoints using the drag law, $F = \mathcal{W} \mu v$, with $\mathcal{W} = \qty{31.7}{\milli\meter}$. 
The energy is then numerically integrated at the original $N$ positions $\{r_i\}$ by computing the finite energy differences $\Delta U_i = F_i |r_{i+1} - r_i|$ and then summing them up: $U(r_i) = \sum_{j=i}^{N-1} \Delta U_j$. 
We take $U(r_N) = 0$, which is reasonable because the sheet is far from the exponentially-decaying meniscus at the final datapoint.

\subsection{Drag model for Stokes regime}
\label{app:drag_model}

For sufficiently large viscosity we take $F=\mathcal{W} \mu v$. 
To determine $\mathcal{W}$, we consider a related scenario: a rigid disk of radius $W$ and zero thickness dragged along the surface of a pool of constant depth, $H$. 
This geometry has $\mathcal{W} = (16/3) W c$, where $c$ is a correction factor that depends on the depth of the pool. 
When $W/H$ is small, $c$ is known to first order: $c = [1 - \beta (16 W)/(9 \pi H) ]^{-1}$ with $\beta=1.004$~\cite{Brenner62}. 
Taking the liquid depth in our system as the meniscus height $h$ plus the petri dish depth, we have $H = \qty{13.0}{\milli\meter}$ and thus $W/H=0.36$. 
Previous experiments by Trahan using rigid disks~\cite{Trahan05} confirm that the above expansion for $c$ is valid at this value of $W/H$. 
We thus obtain $c=1.27$ and $\mathcal{W} = \qty{31.7}{\milli\meter}$.

\subsection{Wrinkle morphology}
\label{app:wrinkle_morphology}

To examine the wrinkle morphology, we modify the setup for high-resolution photography of the films. 
We view the films from above using a fixed focal length macro lens (Nikon NIKKOR 105mm) with extension tubes totaling 72 mm in length. 
We light the meniscus using three broad-beamed LED light bulbs covering a range of incidence angles. 
Holding the film in place using a metal scribe mounted on a precision three-axis stage, we adjust the vertical position of the probe to minimize any indentation from the scribe. 
We tested the effect of the stylus indentation on the observed wrinkle patterns: 
Whereas large indentation depths did alter the wrinkle patterns over the entire film, the smaller indentation depths that we use here, did not. 

Using the three-axis stage, we moved the sheet from $x = 3.3$ to $11.3$ mm in increments of approximately $100$~$\mu$m, recording still photographs along the way. 
Figure~\ref{fig:S2} shows three images along this sequence, where the fluid is a water-glycerol mixture chosen to match the interfacial curvatures in the dynamical experiments of Fig.~\ref{fig:3}.
In Fig.~\ref{fig:S2}a, we also show the predicted extent of the unwrinkled region~\cite{Schrecengost25}, which is in good agreement with the observed pattern. 
The geometric model predicts that the unwrinkled core grows with increasing $x$; instead we see the unwrinkled core grow as stretching effects become more important. 
The unwrinkled core in Figs.~\ref{fig:S2}b and in ~\ref{fig:S2}c is thus due to stretching effects, which are not included in the geometric model.

\section{Energy in the geometric regime}
\label{app:energy}

\subsection{Assumptions}

In Ref.~\cite{Schrecengost25}, we have computed the shape of a circular sheet placed on a liquid interface with uniform principal curvatures $\kappa_x$ and $\kappa_y$.
We have neglected the effect of gravity.
We have considered a liquid interface of finite size, its projection on the horizontal plane being a circle with radius $L>W$.
Its principal curvatures are set by pinning the edge of the interface to a frame with height $\zeta(L,\theta)=\Delta\kappa L^2\cos(2\theta)/4$ and applying a pressure $P=-2\gamma H$ under the interface, with $\gamma$ the interfacial tension, $H=(\kappa_x+\kappa_y)/2$ the mean curvature and $\Delta\kappa =\kappa_x-\kappa_y$ the curvature difference.
The shape of the sheet has been computed in the geometric regime, that is, when the sheet is inextensible yet free to bend at zero energy cost.

Here, we use the same setting to compute the energy difference $\Delta U$ between placing the sheet on such a curved interface and placing the same sheet on a flat interface.
The energy depends on the radius of the liquid interface through terms proportional to $L^{-4}$, so that it converges quickly to the infinite interface limit, which we use in the main text.
We also use this property to approximate the energy cost of placing the sheet on an interface with spatially varying curvatures by this cost on an interface with uniform curvatures, using the curvatures at the center of the sheet. 
This approximation is expected to hold if the curvature variations are small at the scale of the sheet. 
This approximation is used in the main text even though the condition is not strictly met in our experiments.

Finally, the lighten the notations, we use the radius of the sheet $W$ as our unit length, which sets $W=1$.
The $W$ dependence can be restored from dimensional arguments at the end of the calculation.

\subsection{Shape of the sheet and liquid interface}

We recall here the results of Ref.~\cite{Schrecengost25} for the shape of the sheet and the shape of the interface.
The height of the bare liquid interface is:
\begin{equation}\label{eq:oop_bare}
  \zeta_0(r,\theta)=\frac{H}{2}(r^2-L^2)+\frac{\Delta \kappa}{4}r^2\cos(2\theta).
\end{equation}

The height of the sheet has the general form, for $r\leq W=1$,
\begin{equation}
  \zeta(r, \theta)=c_0(r)+c_2(r)\cos(2\theta),
\end{equation}
where the two functions $c_0(r)$ and $c_2(r)$ are written explicitly below.
The height of the liquid interface deformed by the sheet is, for $r\geq 1$,
\begin{equation}\label{eq:liquid_height_gen}
  \zeta(r,\theta) = \frac{H}{2}(r^2-L^2) + \left(ar^2+\frac{b}{r^2}\right)\cos(2\theta),
\end{equation}
where the constants $a$ and $b$ are given by
\begin{align}
  a & = \frac{\frac{1}{4}\dk -c_2(1)L^{-4}}{1-L^{-4}},\label{eq:liquid_a}\\
  b & = \frac{c_2(1)-\frac{1}{4}\dk}{1-L^{-4}}.\label{eq:liquid_b}
\end{align}

The shape of the sheet depends on the Gaussian curvature of the bare interface, $K=\kappa_x\kappa_y$.
If the Gaussian curvature is positive, which is the case in our experiments, the shape of the sheet is cylindrical for $r\leq\ell$, where $\ell$ satisfies
\begin{equation}
  \ell^2\left[3-\ell+\frac{1-\ell}{L^4}\right] = \frac{\dk}{H}.
\end{equation}
In the inner region ($r\leq \ell$),
\begin{align}
  c_0'(r) & = H\ell r,\\
  c_2(r) & = \frac{H\ell}{2}r^2.
\end{align}
and in the outer region ($r\geq \ell$),
\begin{align}
  c_0'(r)&=Hr^2,\\
  c_2(r)&=H\ell^2 r-\frac{H\ell^3}{2}.
\end{align}
In particular, the height of the edge of the sheet is
\begin{equation}
  c_2(1)=\frac{\Delta\kappa-(1-L^{-4})H\ell^2}{2(1+L^{-4})}.
\end{equation}

For completeness, we also give the shape for a negative Gaussian curvature:
\begin{align}
  c_0(r) & = Cr^2+c_0(0),\\
  c_2(r) & = Cr^2,
\end{align}
corresponding to a cylindrical shape, with
\begin{equation}\label{eq:C_k2neg}
  C=\frac{\left(1-L^{-4}\right)H+\Delta\kappa}{2(3-L^{-4})}.
\end{equation}

\subsection{In-plane displacement and strain}\label{}

It will become apparent in the next section that the out-of-plane displacement of the sheet is not enough to determine the energy of a sheet-interface configuration.
The in-plane displacement is also required, and we determine it in this section.

\subsubsection{General expressions}

Besides the out-of-plane displacement $\zeta(r,\theta)$, we determine the radial displacement $u_r(r,\theta)$ and the orthoradial displacement $u_\theta(r,\theta)$.

The rest configuration of the sheet is given by
\begin{equation}
  \XX_0(r,\theta) = \begin{pmatrix}
    r\cos(\theta) \\ r\sin(\theta)\\ 0
  \end{pmatrix},
\end{equation}
and the rest metric is
\begin{equation}
  g_0 = \partial_i\XX\cdot\partial_j\XX = \begin{pmatrix}
    1 & 0 \\ 0 & r^2
  \end{pmatrix}.
\end{equation}

\begin{widetext}

The deformed configuration is given by
\begin{equation}
  \XX(r,\theta) = \begin{pmatrix}
    (r+u_r)\cos(\theta)-u_\theta\sin(\theta) \\ 
    (r+u_r)\sin(\theta)+u_\theta\cos(\theta)\\ 
    \zeta
  \end{pmatrix}.
\end{equation}
To compute the metric $g$ in the deformed configuration and deduce the strain $\epsilon$, we restrict ourselves to the lowest order in the displacements: order 1 for the in-plane displacements $u_r$ and $u_\theta$, order 2 for the out-of-plane displacement $\zeta$.
We find
\begin{equation}
  \epsilon = \frac{g-g_0}{2}
  = \begin{pmatrix}
    \partial_r u_r+\frac{1}{2}(\partial_r\zeta)^2 & 
    \frac{1}{2}[-u_\theta+\partial_\theta u_r+r\partial_r u_\theta+(\partial_r\zeta)(\partial_\theta\zeta)]\\
    \frac{1}{2}[-u_\theta+\partial_\theta u_r+r\partial_r u_\theta+(\partial_r\zeta)(\partial_\theta\zeta)] &
    r(u_r+\partial_\theta u_\theta) + \frac{1}{2}(\partial_\theta\zeta)^2
  \end{pmatrix}
\end{equation}
The derivatives with respect to $r$ and $\theta$ having different dimensions, the different components of the strain have different dimensions.
The physical strain is
\begin{equation}
  \label{eq:strain_gen}
  \tilde \epsilon = g_0^{-1/2}\epsilon g_0^{-1/2} = 
  \begin{pmatrix}
    \partial_s u_r+\frac{1}{2}(\partial_s\zeta)^2 & \dots \\
    \frac{1}{2s}[-u_\theta+\partial_\theta u_r+s\partial_s u_\theta+(\partial_s\zeta)(\partial_\theta\zeta)] &
    \frac{u_r+\partial_\theta u_\theta}{s} + \frac{1}{2s^2}(\partial_\theta\zeta)^2
  \end{pmatrix}.
\end{equation}
We omit the tilde in the following.

\subsubsection{General ansatz}

We have assumed a vertical displacement of the form
\begin{equation}\label{eq:ansatz_z}
  \zeta(r,\theta) = c_2(r)\cos(2\theta)+c_0(r).
\end{equation}
For symmetry reasons, we propose the following form for the in-plane displacement:
\begin{align}
  u_r(r,\theta) & = a_4(r)\cos(4\theta)+a_2(r)\cos(2\theta)+a_0(r), \label{eq:ansatz_ur}\\
  u_\theta(r,\theta) & = b_4(r)\sin(4\theta)+b_2(r)\sin(2\theta). \label{eq:ansatz_ut}
\end{align}

Inserting these ansatz in the general expression for the strain (Eq.~(\ref{eq:strain_gen})), we find:
\begin{align}\label{eq:strain_gen_ansatz_ss}
  \epsilon_{rr} & = \left(a_4'+\frac{c_2'^2}{4} \right)\cos(4\theta)+(a_2'+c_2'c_0')\cos(2\theta)+a_0'+\frac{c_2'^2}{4}+\frac{c_0'^2}{2},\\
  \epsilon_{r\theta} & = \frac{1}{2r}\left[(-4a_4-b_4+rb_4'-c_2c_2')\sin(4\theta)+(-2a_2-b_2+rb_2'-2c_2c_0')\sin(2\theta) \right],\label{eq:strain_gen_ansatz_st}\\
  \epsilon_{\theta\theta} & = \frac{1}{r^2}\left[(ra_4+4rb_4-c_2^2)\cos(4\theta)+(ra_2+2rb_2)\cos(2\theta)+ra_0+c_2^2 \right]. \label{eq:strain_gen_ansatz_tt}
\end{align}

\end{widetext}

\subsubsection{Negative Gaussian curvature}
\label{sec:neg_curv_shape}

When the Gaussian curvature of the bare interface is negative, we predict that the sheet is cylindrical, with $c_0(r)-c_0(0)=c_2(r)=Cr^2$.
The following in-plane displacements cancel the strain (\ref{eq:strain_gen_ansatz_ss}-\ref{eq:strain_gen_ansatz_tt}):
\begin{align}
  a_4(r) & = -\frac{C^2}{3}r^3,\label{eq:a4_k2neg}\\
  a_2(r) & = -\frac{4C^2}{3}r^3,\\
  a_0(r) & = -C^2 r^3,\\
  b_4(r) & = \frac{C^2}{3}r^3,\\
  b_2(r) & = \frac{2C^2}{3}r^3. \label{eq:b2_k2neg}
\end{align}

\subsubsection{Positive Gaussian curvature}
\label{sec:pos_curv_shape}

When the Gauss curvature is positive, the shape is cylindrical for $r\leq \ell$, with $C=H\ell/2$; in this region, the in-plane displacement is therefore given by Eqs.~(\ref{eq:a4_k2neg}--\ref{eq:b2_k2neg}).
For $r\geq \ell$, the out-of-plane displacement is given by
\begin{align}
  c_0'(r)&=Hr^2,\\
  c_2(r)&=H\ell^2 r-\frac{H\ell^3}{2}.
\end{align}

Under radial tension, the radial strain $\err$ should be zero, as well as the shear strain $\ert$ (otherwise, the strain would have a positive eigenvalue).
Setting these two components to zero and using the continuity of the in-plane displacement, we find, for $r\geq\ell$,
\begin{align}
  a_4(r) & = -\frac{H^2\ell^4}{4}r+\frac{H^2\ell^5}{6},\label{eq:a4_k2pos}\\
  a_2(r) & = -\frac{H^2\ell^2}{3}r^3,\\
  a_0(r) & = -\frac{H^2}{10}r^5-\frac{H^2\ell^4}{4}r+\frac{H^2\ell^5}{10},\\
  b_4(r) & = \frac{H^2\ell^4}{4}r-\frac{H^2\ell^5}{6},\\
  b_2(r) & = \frac{2H^2\ell^2}{3}r^3-H^2\ell^3 r^2 + \frac{H^2\ell^4}{2}r. \label{eq:b2_k2pos}
\end{align}

We note that these expressions give access to the azimuthal strain $\ett$ (Eq.~(\ref{eq:strain_gen_ansatz_st})), which takes the form $\ett(r,\theta)=[e_4(r)\cos(4\theta)+e_2(r)\cos(2\theta)+e_0(r)]/r^2$ with
\begin{align}
  e_4(r) & = -\frac{H^2\ell^4}{4}(r-\ell)^2,\\
  e_2(r) & = H^2\ell^2 r^2 (r-\ell)^2,\\
  e_0(r) & = -\frac{H^2}{10}r^6+\frac{3H^2\ell^4}{4}r^2-\frac{9H^2\ell^5r}{10}+\frac{H^2\ell^6}{4}.
\end{align}

\subsection{Energy}

\subsubsection{Bare liquid interface}\label{}


We start by computing the energy of the bare liquid interface, which contains two contributions, the interfacial energy and a term coming from the imposed pressure condition:
\begin{equation}\label{eq:energy_sm}
  U = \gamma A-PV = \gamma(A+2HV),
\end{equation}
where $A$ is the area of the liquid interface and $V$ the volume of liquid contained below it:
\begin{align}
  A & = \int \sqrt{1+[\nabla\zeta(\rr)]^2}\dd\rr \simeq \pi L^2 + \frac{1}{2}\int[\nabla\zeta(\rr)]^2\dd\rr,\label{eq:area_bare}\\
  V & = \int \zeta(\rr)\dd\rr,
\end{align}
where the integrals run over the disc of radius $L$, and the second equality in Eq.~\eqref{eq:area_bare} corresponds to the small slope limit.
It can be checked that minimizing the energy~\eqref{eq:energy_sm} with respect to the height of the interface yields Eq.~\eqref{eq:oop_bare}.

Using the height of the interface~\eqref{eq:oop_bare}, we obtain the energy of the interface:
\begin{equation}\label{eq:energy_bare}
  \frac{U\ind{bare}}{\pi\gamma} = L^2-\frac{H^2 L^4}{4}+\frac{\dk^2 L^4}{16}.
\end{equation}

\begin{widetext}

\subsubsection{Liquid interface deformed by the sheet}\label{}

When the sheet is placed on the interface, the area covered by the sheet should be removed from the energy~\eqref{eq:energy_sm}.
The area covered by the sheet is
\begin{equation}
  A\ind{covered}=\pi + \frac{1}{2}\int_{r\leq 1}\left[\nabla\zeta(\rr)\right]^2\dd r  + \int_0^{2\pi} u_r(1,\theta) \dd\theta.
\end{equation}
The last term is the motion of the edge of the sheet, which involves the radial in-plane displacement.
Hence, the energy in the presence of the sheet is
\begin{equation}
  \frac{U}{\gamma}=\pi(L^2-1)+ \frac{1}{2}\int_{r>1}\left[\nabla\zeta(\rr)\right]^2\dd r  
  - \int_0^{2\pi}\dd\theta u_r(1,\theta)
  + 2H\int\zeta(\rr)\dd\rr.
\end{equation}

%
%
%
%
%
%

With the height~\eqref{eq:liquid_height_gen}, the second term is given by
\begin{align}
  \frac{1}{2}\int_{1<r<L}(\nabla\zeta)^2\dd\rr &= \frac{1}{2}\int_{1<r<L} \left([\partial_r\zeta(r,\theta)]^2 + r^{-2}[\partial_\theta\zeta(r,\theta)]^2\right)r\dd r\dd\theta\\ 
  &= \frac{\pi H^2}{4}(L^4-1)+\pi (L^4-1) \left(a^2+\frac{b^2}{L^4} \right)\\
  & = \frac{\pi H^2}{4}(L^4-1)+\pi \left[ \frac{\left(c_2(1)-\frac{1}{4}\dk L^4 \right)^2}{L^4-1} + \frac{1}{1-L^{-4}}\left(c_2(1)-\frac{\dk}{4} \right)^2 \right],
\end{align}
where we have used the expression of the coefficients $a$ and $b$.

The third term is
\begin{equation}
  \int_0^{2\pi}\dd\theta u_r(1,\theta)=2\pi a_0(1).
\end{equation}

The fourth term involves the volume of liquid, which can be split into two contributions:
\begin{equation}
  \int\zeta(\rr)\dd\rr = V_s+V_i.
\end{equation}
The first is the volume of liquid below the sheet,
\begin{equation}
  V_s = \int_0^1 r \dd r \int_0^{2\pi}\dd\theta \zeta(r,\theta)
  = 2\pi\int_0^1 r c_0(r)\dd r
  = -\pi\int_0^1 r^2 c_0'(r)\dd r + \frac{\pi}{2}H(1-L^2),
\end{equation}
where we have integrated by part and used the boundary condition $c_0(1)=\frac{H}{2}(1-L^2)$.
The second is the volume of liquid below the free interface, 
\begin{equation}
  V_i = -\frac{\pi H}{4}(L^4-2L^2+1).
\end{equation}

\subsubsection{Energy difference}

We are interested by the difference between the energy gain of placing the sheet on a flat interface, which is $\pi\gamma W^2=\pi\gamma$, and the energy gain of placing the sheet on a curved interface:
\begin{equation}
  \ugeom =\pi\gamma - (U\ind{bare}-U).
\end{equation}
From the expressions above, it is given by
\begin{align}
  \frac{\ugeom}{\pi\gamma}&=1-\frac{U\ind{bare}}{\pi\gamma}+\frac{U}{\pi\gamma}\\
  &= \frac{H^2}{4}+ (L^4-1) \left(a^2+\frac{b^2}{L^4} \right)-\frac{\dk^2 L^4}{16}-2H\int_0^1 r^2 c_0'(r)\dd r-2a_0(1).
\end{align}
Using the expressions of $a$ and $b$ (Eqs.~\eqref{eq:liquid_a} and~\eqref{eq:liquid_b}), we obtain
\begin{equation}\label{eq:du_sm}
  \frac{\ugeom}{\pi\gamma}
  = \frac{H^2}{4}+ \frac{\Delta\kappa^2-8c_2(1)\Delta\kappa+8c_2(1)^2-8L^{-4}c_2(1)^2}{8(1-L^{-4})}-2H\int_0^1 r^2 c_0'(r)\dd r-2a_0(1). 
\end{equation}

In the limit $L\to\infty$, the energy reduces to
\begin{equation}\label{eq:du_Linf}
  \frac{\ugeom}{\pi\gamma}
  = \frac{H^2}{4}+ \frac{\Delta\kappa^2}{8}-c_2(1)\Delta\kappa+c_2(1)^2-2H\int_0^1 r^2 c_0'(r)\dd r-2a_0(1). 
\end{equation}
Interestingly, only the curvature difference part of the energy~\eqref{eq:du_sm} depends on the size of the interface.

\subsubsection{Negative Gaussian curvature}\label{}

With the shape described in Sec.~\ref{sec:neg_curv_shape}, the energy (\ref{eq:du_sm}) is 
\begin{equation}\label{eq:energy_k2neg}
  \frac{\ugeom}{\pi\gamma} = \frac{H^2}{4}+\frac{\dk^2}{8(1-L^{-4})}-\left(H +\frac{\dk}{1-L^{-4}}\right)C + \frac{3-L^{-4}}{1-L^{-4}}C^2.
\end{equation}
With the value of $C$ obtained from force balance (Eq.~(\ref{eq:C_k2neg})), we get
\begin{equation}
  \frac{\ugeom}{\pi\gamma} = \frac{H^2}{4}+\frac{\dk^2}{8(1-L^{-4})}-\frac{[(1-L^{-4})H+\dk]^2}{12(1-L^{-4})(1-\frac{L^{-4}}{3})}.
\end{equation}
In the limit $L\to\infty$ ($M\to 0$), it reduces to
\begin{equation}\label{eq:du_neg}
  \frac{\ugeom}{\pi\gamma} = \frac{H^2}{4}+\frac{\dk^2}{8}-\frac{(H+\dk)^2}{12}=\frac{\kappa_y^2}{6}.
\end{equation}

\end{widetext}

\subsubsection{Positive Gaussian curvature}\label{}

With the shape described in Sec.~\ref{sec:pos_curv_shape}, the energy (\ref{eq:du_sm}) can be computed explicitly with 
\begin{align}
  \int_0^1 r^2 c_0'(r)\dd r = \frac{H}{20}\left(4+\ell^5\right).
\end{align}

\subsubsection{Isotropic case}

In the isotropic case, $\Delta\kappa=0$, $\ell=0$, and the nonzero displacements are
\begin{align}
  a_0(r) & = -\frac{H^2 r^5}{10},\\
  c_0'(r) & = Hr^2.
\end{align}
As a consequence, the energy~\eqref{eq:du_sm} reduces to
\begin{equation}\label{eq:du_iso}
  \frac{\ugeom}{\pi\gamma}
  = \frac{H^2}{20}
  = \frac{K}{20}.
\end{equation}
The deformation of the interface by the sheet is important: if the sheet merely conformed to the original spherical shape of the interface through wrinkling, this value would instead be $K/12$.

\subsubsection{General form}

Last, we discuss the general form of the energy~\eqref{eq:du_sm}, which can be deduced from the expressions above.
We first consider the $L\to\infty$ limit.
The out-of-plane displacement is proportional to the curvatures of the interface, so that we can write it as $\zeta(r,\theta)=\kappa_x \bar\zeta(r,\theta;\kappa_y/\kappa_x)$.
Correspondingly, the in-plane displacements are quadratic in the curvatures, and we can write them as $u_\nu(r,\theta)=\kappa_x^2\bar u_\nu(r,\theta;\kappa_y/\kappa_x)$, with $\nu\in\{r,\theta\}$.
As a consequence, the energy difference~\eqref{eq:du_Linf}, which is quadratic in the out-of-plane displacement and linear in the in-plane displacements, can be written under the general form
\begin{equation}\label{eq:du_gen_form}
  \ugeom = \gamma W^4|K|f\left(\frac{\kappa_y}{\kappa_x}\right),
\end{equation}
where we have made explicit the dependence on the size of the sheet.
The function $f(k)$ encodes the anisotropy of the cost; it is shown in Fig.~\ref{fig:4} and in Fig.~\ref{fig:energy}.
From the energy for negative Gaussian curvatures, Eq.~\eqref{eq:du_neg}, we deduce $f(k)=\pi|k|/6$ for $-1<k<0$.
From the energy in the isotropic case, Eq.~\eqref{eq:du_iso}, we deduce $f(1)=\pi/20$.
We note that $f(1)<f(-1)$: peaks and valleys are covered more efficiently than saddles.

For a finite interface, the energy gain also depends on the ratio $L/W$.
The function $f(k)$ is also shown for $L=1.2W$ in Fig.~\ref{fig:energy}.
The finite interface results can be compared to a numerical energy minimisation.


\subsection{Numerical energy minimization with Surface Evolver}

Reference~\cite{Schrecengost25} used a numerical energy minimization procedure in the ``Surface Evolver'' software~\cite{brakke1992SurfaceEvolver} to measure the shape of a sheet on an interface of general curvature. 
Here we adapt this procedure to measure the energy gain.
Note that the energy is linear in the in-plane displacements and quadratic in the out-of-plane displacement, so that it is more difficult to measure than the out-of-plane displacement.

\begin{figure}
  \centering
  \includegraphics[width=.8\linewidth]{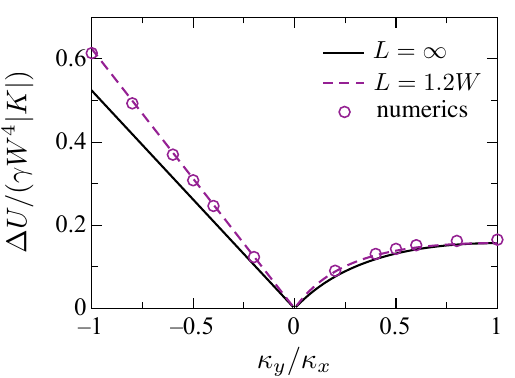}
  \caption{Energy gain of placing the sheet on a curved interface minus the energy gain of placing the sheet of a flat interface, normalized by the absolute value of the Gaussian curvature as a function of the ratio of curvatures for $L=1.2W$ (dashed line) and $L=\infty$ (solid line).
    The numerical energy minimization (circles) used $L=1.2W$, $\kappa_x=0.1$ and $\kappa_y\in[-0.1,0.1]$.}
  \label{fig:energy}
\end{figure}

The energy normalized by the Gaussian curvature as a function of the anisotropy $\kappa_y/\kappa_x$ for $L/W=1.2$ is compared to the theoretical prediction in Fig.~\ref{fig:energy}.



%
%

\section{Dynamics on low viscosity liquids}
\label{app:dynamics}

\subsection{Model and prediction}

We consider a circular sheet with radius $W$, which we assume to be rigid, on a liquid bath with mass density $\rho$ and dynamic viscosity $\mu$. 
The kinematic viscosity is $\nu=\mu/\rho$.
We consider that the sheet has a rectilinear motion with velocity $v(t)$ and is submitted to an external force $F(t)$.
We wish to compute the relation between $F(t)$ and $v(t)$.

In the overdamped regime, the force has to balance the Stokes drag $F\ind{S}(t)=-\mcW\mu v(t)$, so that 
\begin{equation}\label{eq:overdamped}
  F(t)=-F\ind{S}(t)=\mcW\mu v(t).
\end{equation}
The quantity $\mcW$ is given in the main text: $\mcW = 16cW/3$, with $c = [1 - \beta (16 W)/(9 \pi H) ]^{-1}$ and $\beta=1.004$~\cite{Brenner62}. 
We will work in Fourier space, where the overdamped relation reads
\begin{equation}
  \tilde F(\omega)
  =-\tilde F\ind{S}(\omega)
  =\mcW\mu\tilde v(\omega).
\end{equation}

For lower viscosities, where inertia has to be taken into account, we first consider an infinite plate oscillating over a liquid bath.
In the linear regime of the Navier-Stokes equation, the velocity field in the fluid can be solved exactly and the viscous stress on the plate can be computed~\cite{landau1987FluidMechanics}:
\begin{equation}
  \tilde\sigma(\omega)=-\sqrt{i\rho\mu\omega}\tilde v(\omega),
\end{equation}
where the sign of the square root is chosen so that power is dissipated: for $\omega>0$, this imposes $\sqrt{i\omega}=(1+i)\sqrt{\omega/2}$ and $\sqrt{-i\omega}=(1-i)\sqrt{\omega/2}$.
For a finite sheet, the force is the product of the stress with the area of the sheet: this is the Basset force
\begin{equation}\label{eq:basset}
  \tilde F\ind{B}(\omega)=-\pi W^2\sqrt{i\rho\mu\omega}\tilde v(\omega).
\end{equation}
This expression can be understood qualitatively from the fact that the thickness of the liquid layer entrained by the sheet scales as $h(\omega)=\sqrt{\nu/\omega}$, so that the liquid mass moving with the sheet is $m(\omega)=\pi W^2h(\omega)\rho=\pi W^2\rho \sqrt{\nu/\omega}$.
The Basset force is the mass times the acceleration, which scales as $\omega\tilde v(\omega)$, leading to 
\begin{equation}
  \tilde F\ind{B}(\omega)\sim \omega m(\omega)\tilde v(\omega)
  =\pi W^2 \sqrt{\rho\mu\omega}\tilde v(\omega).
\end{equation}
At large frequencies, $h(\omega)$ becomes smaller and smaller, hence we expect that the force should be given by the product of the stress on an infinite plate with the area of the sheet.
We conclude that Eq.~\eqref{eq:basset} is asymptotically exact, without any geometric factor.
Such geometric factor may enter at intermediate frequencies.

At low frequencies, the Basset force~\eqref{eq:basset} vanishes and the drag is given by the Stokes drag.
Since the inertia of the sheet itself is negligible, the external force has to balance the Stokes drag and the Basset force:
\begin{align}\label{eq:bbo}
  \tilde F(\omega)
  &=-\tilde F\ind{S}(\omega)-\tilde F\ind{B}(\omega)\\
  &=\left(\mcW\mu + \pi W^2\sqrt{i\rho\mu\omega}\right)\tilde v(\omega)\\
  &=\mcW\mu\left(1+\sqrt{i\tau\omega}\right)\tilde v(\omega),
\end{align}
where we have introduced the characteristic time
\begin{equation}
  \tau = \rho\mu\left(\frac{\pi W^2}{\mcW\mu}\right)^2
  =\left(\frac{3\pi}{16 c}\right)^2 \frac{W^2}{\nu}.
\end{equation}
Given the value $c\simeq 1.27$ given in App.~\ref{app:drag_model}, the numerical prefactor is $a=[3\pi/(16 c)]^2\simeq 0.22$.
Equation~\eqref{eq:bbo} is the Basset-Boussinesq-Oseen equation, where the mass of the sheet as well as the added mass have been neglected.
We can invert it to express the velocity has a function of the force,
\begin{equation}
  \tilde v(\omega)=\frac{\tilde F(\omega)}{\mcW\mu\left(1+\sqrt{i\tau\omega}\right)}.
\end{equation}
Finally, the Fourier transform can be inverted, leading to
\begin{equation}\label{eq:bbo_real}
  v(t)=\frac{1}{\mcW\mu}\int_0^t G(t-t')F(t')dt',
\end{equation}
where 
\begin{equation}
  G(t)=\frac{1}{\sqrt{\pi \tau t}}-\frac{1}{\tau}e^{t/\tau}\mathrm{erfc}\left(\sqrt{\frac{t}{\tau}}\right).
\end{equation}

\subsection{Comparison to experiments}

The Basset-Boussinesq-Oseen equation~\eqref{eq:bbo_real} is solved for each experiment through the following steps:
\begin{enumerate}
  \item The side view of the meniscus is fitted to the numerical solution of the Young-Laplace equation, as described in App.~\ref{app:interfacial_curvature_analysis}, and the principal curvatures $\kappa_x$ and $\kappa_y$ are deduced.
  \item From the principal curvatures and the parameters of the sheet (radius $W$, thickness $t$, Young's modulus $E$ and Poisson's ratio $\Lambda$) and of the interface (surface tension $\gamma$), the energies of the Barakat \& Squires $U\ind{plate}(x)$ (Eq.~\eqref{eq:platetheory_K}) and of the geometric model $U\ind{geom}(x)$ (Eq.~\eqref{eq:du2}) are computed numerically with a large spatial sampling.
  \item The energy $U(x)$ is estimated pointwise by a smooth minimum function of the energies $U\ind{str}(x)$ and $U\ind{geom}(x)$:
  \begin{equation}
    U(x)=\left[U\ind{str}(x)^{-1}+U\ind{geom}(x)^{-1}\right]^{-1}.
  \end{equation}
  \item The resulting sampled energy is interpolated to a B-spline function through the Scipy function \texttt{scipy.interpolate.make\_splrep}~\cite{virtanen2020SciPy10}, and the force is computed by a derivative:
  \begin{equation}
    F(t) = -\frac{\partial U}{\partial x}(x(t)).
  \end{equation}
  \item The dynamics is integrated from the initial position of the sheet $x_0$ with the Euler method.
\end{enumerate}

\begin{figure}
  \includegraphics[width=\textwidth]{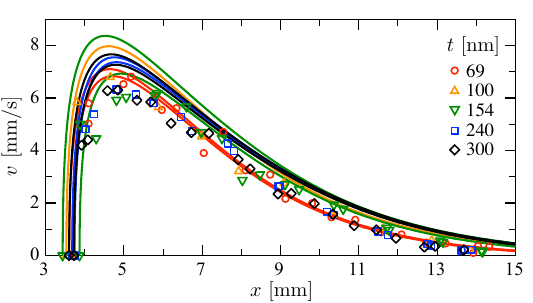}
  \caption{
    Detailed velocity predictions for all the film thicknesses on water.
    The experimental data are the same as Fig.~\ref{fig:2}; here the finite-velocity theory curves for each film are shown, Eq.~\eqref{eq:dynamics_memory}. 
  }
  \label{fig:S4}
\end{figure}

For the water-glycerol experiments with viscosities $\mu=\qty{1.8}{\centi\poise}$ and $\qty{3.5}{\centi\poise}$, which do not collapse onto the experiments in the overdamped regime, the results are shown in Fig.~\ref{fig:3}(b).
For the water experiments, the results are shown in Fig.~\ref{fig:S4}.
The main source of variation in the model is due to the initial position of the sheet.
Only the orange curve, corresponding to a thickness $t=\qty{100}{\nano\meter}$, is shown in the main text.

\end{document}